\documentclass[11pt,letterpaper]{article}
\usepackage[T1]{fontenc}
\usepackage[english]{babel}
\usepackage[textwidth=6in,textheight=8.5in,centering]{geometry}
\usepackage{amsmath,amssymb,amsthm,mathtools}
\usepackage{mathabx}
\DeclareMathSymbol{\dagger}{\mathbin}{symbols}{"79}
\usepackage{graphicx,booktabs,subcaption}
\usepackage{natbib}
\usepackage[nodisplayskipstretch]{setspace}
\usepackage[compact]{titlesec}
\usepackage{xcolor}
\usepackage[colorlinks,linkcolor=black,citecolor=blue,urlcolor=blue]{hyperref}

\allowdisplaybreaks
\numberwithin{equation}{section}

\newtheorem{Mth}{Theorem}
\newtheorem{Con}{Condition}
\newtheorem{Cor}{Corollary}
\DeclareMathOperator*{\argmin}{argmin}

\hypersetup{
  pdftitle={Beyond overall similarity: Element-wise local transfer learning for high-dimensional Gaussian graphical models},
  pdfauthor={Liyang Yang, Guojun Zhu, Mingyang Ren},
  pdfkeywords={Gaussian graphical models, high dimensional data, local similarity, single-cell subgroups, transfer learning},
  bookmarksnumbered=true
}
\title{\bfseries
  Beyond overall similarity: Element-wise local\\
  transfer learning for high-dimensional\\
  Gaussian graphical models}

\author{Liyang Yang\(^{1}\), Guojun Zhu\(^{2,\dagger}\), and Mingyang Ren\(^{1,\dagger}\)\\[10pt]
  \footnotesize\fontfamily{ptm}\selectfont
  \hypersetup{urlcolor=blue!55!black}\begin{tabular}{@{}c@{}}
    \textsuperscript{1}\,School of Mathematical Sciences, Shanghai Jiao Tong University,
    \href{mailto:yangliyang@sjtu.edu.cn}{yangliyang@sjtu.edu.cn},
    \href{mailto:mingyangren@sjtu.edu.cn}{mingyangren@sjtu.edu.cn}\\[3pt]
    \textsuperscript{2}\,School of Mathematical Sciences, University of Chinese Academy of Sciences,
    \href{mailto:zhuguojun23@mails.ucas.ac.cn}{zhuguojun23@mails.ucas.ac.cn}
  \end{tabular}}
\date{}

\begin{document}
\begingroup
\setlength{\tabcolsep}{0pt}
\maketitle
\endgroup

\begin{abstract}
\normalsize
High-dimensional Gaussian graphical models provide a powerful framework for uncovering conditional dependence structures in complex biological systems, but their estimation can be unstable when data in a target domain are limited. Related datasets offer valuable auxiliary information, yet cross-domain similarity is rarely uniform across an entire network. Existing transfer learning methods primarily characterize relatedness at the overall level and may therefore overlook informative structures that vary from edge to edge. We introduce the concept of element-wise local similarity, under which each target edge may be associated with a different set of informative auxiliary domains, and develop a corresponding transfer learning framework for high-dimensional Gaussian graphical models. It enables selective borrowing without prespecifying informative auxiliary domains while allowing the transfer penalty to become locally inactive when auxiliary information is incompatible. Under suitable regularity conditions, we establish the existence of a strict local minimizer whose element-wise error adapts to the more favorable of the local-transfer rate and the target-domain benchmark, thereby providing an explicit safeguard against negative transfer. An application to single-cell subgroups from the same disease identifies biologically interpretable differences in target-network connectivity relative to estimation based on target data alone.

\end{abstract}

\clearpage
\section{Introduction}

Modern biomedical studies rarely stand alone. A population of primary interest, referred to as the target domain, is often accompanied by related data from other cohorts, institutions, tissues, disease stages, experimental platforms, or cellular populations, which form a collection of auxiliary domains. These auxiliary domains offer an opportunity to stabilize high-dimensional network estimation when data in the target domain are limited, but their relevance is seldom uniform: shared biological mechanisms may preserve some relationships, while population, tissue, or cellular context may reshape others. This tension arises broadly in multi-center studies, cross-tissue profiling, and comparisons of disease subtypes. It is particularly visible in single-cell research, where cellular subgroups from the same disease share a common biological background yet can occupy distinct cellular states \citep{ZhangEtAl2018CRC,ZhangEtAl2019CRC}. The challenge is to determine which relationships in the target network can be estimated more accurately with auxiliary data without obscuring its distinctive structure. Addressing that challenge requires a statistical representation that makes network relationships explicit and comparable across domains.

Gaussian graphical models provide such a representation for high-dimensional data, in which edges encode conditional dependence relationships, allowing a complex system to be described through its precision matrix \citep{DrtonMaathuis2017}. This interpretation makes Gaussian graphical models useful for studying conditional associations among high-dimensional features, including genes \citep{YiZhangLinMa2022}. A rich literature has developed sparse precision-matrix estimators through likelihood-based, constrained, and penalized quadratic-loss approaches \citep{FriedmanHastieTibshirani2008,CaiLiuLuo2011,ZhangZou2014}. Yet even sophisticated estimators cannot escape a basic information bottleneck: their accuracy is ultimately limited by the observations available in the target domain. This limitation is especially relevant for rare disease subtypes, narrowly defined clinical cohorts, and low-abundance cellular populations, where few observations may be available for estimating the target network. The availability of related datasets has motivated a substantial literature on joint graphical modeling. By encouraging common sparsity patterns or similar edge values, these methods improve efficiency through the simultaneous estimation of several networks \citep{GuoEtAl2011,DanaherWangWitten2014,PetersonStingoVannucci2015}. Their inferential objective is naturally collective: the networks are learned as a system, and the benefit of information sharing is assessed across that system. Such a perspective is especially appropriate when all domains are of comparable scientific interest. When attention is centered on one prespecified target domain, however, the question is subtly different. An improvement for the collection as a whole need not be inherited uniformly by the network in the target domain. The distinction is one of emphasis: joint estimation seeks an efficient representation of multiple related networks, whereas target-centered learning asks which information from the auxiliary domains can safely improve estimation for one designated target domain. Transfer learning offers a strategy for this class of problems, allowing related auxiliary domains to contribute information while keeping inference focused on the target domain.

Several existing transfer-learning methods are organized around \emph{overall similarity}: an auxiliary domain is regarded as informative when its distributional or structural relationship with the target domain is sufficiently close at an aggregate level \citep{LiCaiLi2023}. For Gaussian graphical models, target estimation uses sparse discrepancies, shared-plus-specific representations, or related structural assumptions to transfer information from auxiliary domains to the target domain \citep{ZhaoMaKolar2026}. This line of research has also expanded beyond Gaussian graphical models to semiparametric graphical models \citep{HeLiHuLiu2022}, which relax restrictive marginal assumptions, and to other structured network settings, including tensor graphical models that exploit multiway structure \citep{RenZhenWang2024}. These developments demonstrate that substantial gains are possible when cross-domain relatedness is modeled carefully, and indiscriminate pooling is avoided. Organizing informativeness at the domain or matrix level is natural when the relationship between an auxiliary domain and the target domain can be summarized coherently by a single overall similarity measure. The coexistence of shared features and distinct cellular states in biomedical data \citep{ZhangEtAl2018CRC} motivates a more granular view of relatedness: an auxiliary domain may agree closely with the target domain in one region of the network and differ sharply in another.

\begin{figure}[!htbp]
\centering
\includegraphics[width=0.9\textwidth]{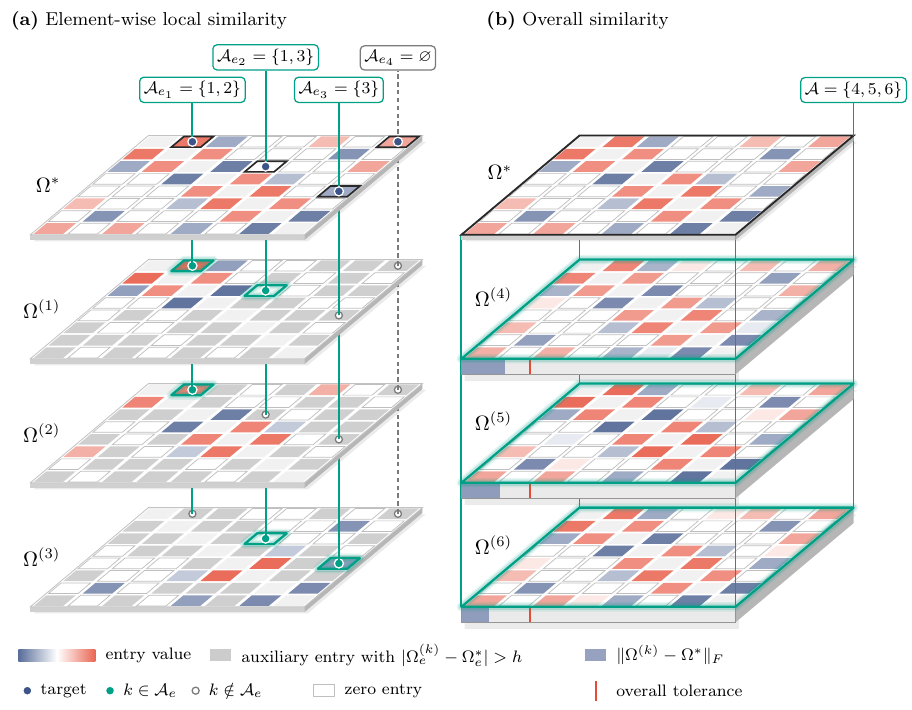}
\caption{Element-wise local similarity and overall similarity with three auxiliary domains in each panel. (a) Element-wise local similarity with auxiliary domains 1--3. (b) Overall similarity with auxiliary domains 4--6.}
\label{fig:local-similarity}
\end{figure}

For multi-domain biological networks, the more pertinent question is often not simply ``Which auxiliary domain is informative?'' but rather ``Which auxiliary domains are informative for this edge?'' We call this phenomenon \emph{element-wise local similarity}. Under this view, every edge in the target network may have its own set of informative auxiliary domains. An auxiliary domain can be informative for one conditional association while being unhelpful, or even misleading, for another. For a given edge, the association strength may be close to the target value in more than one auxiliary domain. \emph{Overall similarity} is retained as an important special case, but is complemented by a local, fine-grained notion of relatedness that better reflects heterogeneous biological systems. Figure~\ref{fig:local-similarity} illustrates this distinction: an overall-similarity view assesses auxiliary relevance for the network as a whole, whereas the element-wise view allows different target edges to borrow from different groups of informative auxiliary domains. In the single-cell setting, this means that distinct cellular subgroups from the same disease may support different portions of the network in the target domain.

Moving the unit of transfer from the domain to the edge creates statistical challenges beyond those addressed by a single overall-similarity decision. Data in the target domain are precisely the information-poor component of the problem and therefore cannot reliably screen the relevant auxiliary domains for every candidate relationship. Local grouping of auxiliary domains must instead be learned from noisy precision-matrix estimates without prespecified labels or a known number of regimes. An incorrect match may create a spurious edge or pull a genuine association toward a value from an incompatible auxiliary domain, producing negative transfer and potentially performing worse than an analysis based only on the target domain. Moreover, edge-specific borrowing decisions cannot be made in isolation: together they must define one symmetric, sparse, and positive-definite precision matrix. A successful procedure must therefore discover local cross-domain structure, borrow only where that structure is compatible with the target domain, and automatically return to target-driven estimation where no trustworthy information from the auxiliary domains is available.

We develop an element-wise local transfer-learning framework to meet these requirements. The procedure begins with separate network estimates for the auxiliary domains. For every off-diagonal entry, it constructs a minimum spanning tree from the auxiliary estimates and removes unusually long links. The resulting connected components represent candidate groups of auxiliary domains for that edge, and sample-size-weighted centroids summarize the auxiliary information within each group. The target network is then estimated under a unified criterion that balances sparsity with local borrowing toward the closest candidate centroid. Different edges may consequently borrow from different groups of auxiliary domains while remaining part of one coherent target precision matrix. Borrowing is not compulsory: when all candidate centroids are incompatible with the target domain, the transfer component becomes locally inactive and the corresponding entry remains governed by data from the target domain.

This work makes four contributions. First, at the conceptual level, it introduces element-wise \emph{local similarity} as a fine-grained notion of cross-domain relatedness. By allowing similarity to vary across edges, this perspective provides an important conceptual complement to the overall similarity that underlies much of the existing transfer-learning literature, while retaining overall similarity as a special case. Second, at the methodological level, we develop an element-wise transfer learning framework requiring neither a prespecified set of informative auxiliary domains nor a common borrowing pattern across edges. Third, at the theoretical level, we establish estimation and support-recovery guarantees, in which informative auxiliary data can improve entrywise accuracy, while the target-only error order is retained when auxiliary data are unhelpful. Fourth, at the application level, our analysis of several single-cell subgroups from the same disease compares local transfer with target-only network estimation. The resulting networks share many edges but differ in selected connections and hub structure, providing biologically interpretable hypotheses about signaling in the target subgroup.

\section{Colorectal Cancer T-Cell Data with Local Similarity}
\label{sec:motivating-example}

T cells in colorectal tumors are of interest because they may influence how patients respond to immunotherapy. Single-cell RNA sequencing has identified several CD4 T-cell subgroups in these tumors \citep{ZhangEtAl2018CRC}. Some help other immune cells respond to the tumor, while others restrain their activity. Single-cell expression profiles allow gene associations to be studied separately within each subgroup.

\begin{figure}[!htbp]
\centering
\includegraphics[width=.88\textwidth]{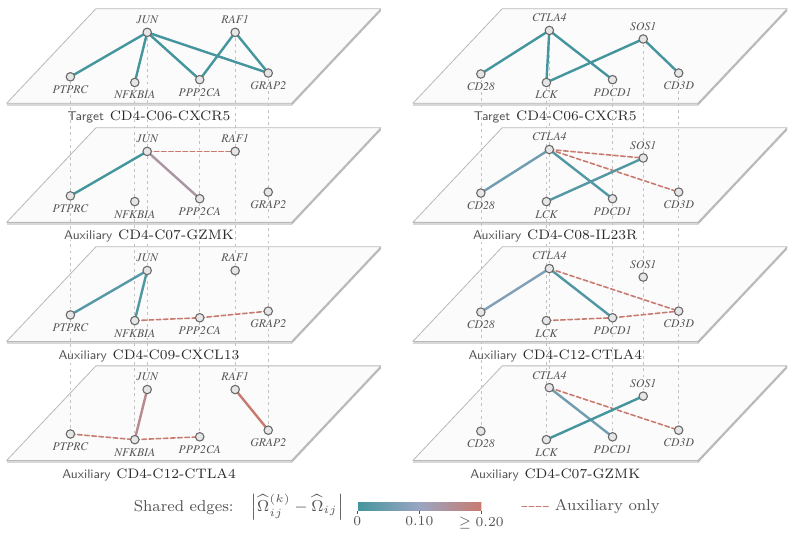}
\caption{Local similarity across colorectal cancer T-cell subgroups. The proposed method estimated the target network and D-trace estimated each auxiliary network.}
\label{fig:subgroup-networks}
\end{figure}

The seven CD4 subgroups in our analysis all come from colorectal tumor tissue and use the same T-cell receptor signaling pathway. Some associations among genes in this pathway may therefore be similar across subgroups, while others may vary with the roles the cells play in the tumor. This distinction matters for the target subgroup, for which only 48 cells are available to estimate a network. Several of the other subgroups are represented by hundreds of cells and could provide useful information about associations they share with the target.

An overall measure of similarity assesses each auxiliary network as a whole. A subgroup whose network differs from the target in many places may still provide useful information about the part they share. Figure~\ref{fig:subgroup-networks} shows that an auxiliary domain can closely match the target on one edge yet differ substantially on another. This insight motivates us to develop a transfer learning method that uses local similarity across subgroups to estimate the target network.

\section{Methodology}
\label{sec:methodology}
\subsection{Data and Model Setting}
\label{sec:method-setting}

Let $X_1,\ldots,X_n$ be independent observations from the target domain, with $X_r\sim N_p(0,\Sigma^*)$, where $\Sigma^*$ is positive definite and $\Omega^*=(\Sigma^*)^{-1}$ is the target precision matrix. For each of $K$ auxiliary domains, we observe independent data $\{X_r^{(k)}:1\le r\le n_k\}$ from $N_p(0,\Sigma^{(k)})$, with precision matrix $\Omega^{(k)}=(\Sigma^{(k)})^{-1}$, $1\le k\le K$. The datasets are mutually independent, and the same $p$ variables are measured on comparable scales across domains. The population means are assumed to be zero.
The target network is an undirected graph $\mathcal G=(V,E)$ with vertex set $V=\{1,\ldots,p\}$. Under the Gaussian model, an edge between $i$ and $j$ is absent if and only if $\Omega^*_{ij}=0$, or equivalently, the two variables are conditionally independent given all the others. We assume that this network is sparse and focus on the high-dimensional setting $p>n$, where the limited target sample makes accurate estimation of its edges difficult. Our goal is to improve estimation of the target network by using relevant information from the auxiliary domains.

An auxiliary precision matrix may differ substantially from $\Omega^*$ as a whole while remaining close to it at particular entries. To describe this local relationship, let $e=(i,j)$ with $i<j$ denote an unordered off-diagonal pair, and write $\Omega_e^{(k)}=\Omega_{ij}^{(k)}$ and $\Omega_e^*=\Omega_{ij}^*$. Define its informative auxiliary set by $\mathcal A_e=\{k\in\{1,\ldots,K\}:|\Omega_e^{(k)}-\Omega_e^*|\le h\}$, where $h\ge0$ specifies the tolerance for similarity between corresponding precision parameters. We refer to this entry-specific relationship as \emph{element-wise local similarity} and use the same set $\mathcal A_e$ for the symmetric coordinate $(j,i)$.
This definition does not require an auxiliary domain to be similar to the target across the entire network. For a given entry $e$, the informative set $\mathcal A_e$ is unknown and may contain a single auxiliary domain or several domains whose parameters are close to $\Omega_e^*$. Moreover, a domain in $\mathcal A_e$ need not belong to $\mathcal A_{e'}$ for another entry $e'$, so different parts of the target network can draw on different sources of auxiliary information. It is also possible that $\mathcal A_e=\varnothing$ for some $e$, meaning that none of the auxiliary domains provides a sufficiently close match for that relationship. When the informative sets coincide across all entries under consideration, they describe the particular case of a common collection of auxiliary domains that is relevant throughout the network.

Element-wise local similarity complements transfer methods organized around \emph{overall similarity}. For example, Trans-CLIME \citep{LiCaiLi2023} assesses auxiliary information through differences between precision matrices at an aggregate level. An auxiliary domain can therefore be useful for particular target entries even when discrepancies elsewhere make it less suitable for transfer at the matrix level. Our formulation allows these locally compatible entries to contribute without requiring the same auxiliary domain to be informative throughout the network.

\subsection{With a Single Auxiliary Domain}
\label{sec:method-single}

We first consider a single auxiliary domain. Let $\widehat\Omega^{(1)}$ be its precision matrix estimate obtained separately by D-trace. For the target data, define the D-trace loss by $L_D(\Omega)=\tfrac12\operatorname{tr}(\Omega^2\hat\Sigma)-\operatorname{tr}(\Omega)$, where $\hat\Sigma=n^{-1}\sum_{r=1}^nX_rX_r^\top$ under the zero-mean model. We estimate the target precision matrix by locally minimizing
\begin{equation}\label{eq:method-single-objective}
 Q_1(\Omega)=L_D(\Omega)
 +\sum_{i\ne j}p_{\lambda_1,a_1}(|\Omega_{ij}|)
 +\sum_{i\ne j}p_{\lambda_2,a_2}(|\Omega_{ij}-\widehat\Omega_{ij}^{(1)}|).
\end{equation}
The first penalty promotes sparsity by shrinking small off-diagonal entries to zero, thereby selecting the target edges. The second encourages compatible target entries to approach their auxiliary estimates; diagonal entries are unpenalized. Both use the minimax concave penalty (MCP; \citealp{Zhang2010}), defined by $p_{\lambda,a}(t)=\int_0^t(\lambda-u/a)_+\,du$ for $t\ge0$. The derivative of MCP vanishes beyond its threshold $a\lambda$. Thus, sufficiently large target edges are not further shrunk by the sparsity penalty, while an auxiliary estimate close to a target entry can still exert a local fusion effect. Conversely, if the auxiliary estimate is sufficiently far from that entry, the fusion penalty is locally constant and exerts no local shrinkage force. This separation of roles allows compatible auxiliary information to contribute while limiting the influence of incompatible values. Other penalties with a flat derivative, such as smoothly clipped absolute deviation (SCAD; \citealp{FanLi2001}), may offer a similar mechanism, but our analysis and implementation focus on MCP.

\subsection{With Multiple Auxiliary Domains}
\label{sec:method-multiple}

With multiple auxiliary domains, the estimates for a given precision matrix entry may form several groups, only some of which are compatible with the target. We estimate each auxiliary precision matrix separately by D-trace \citep{ZhangZou2014}, obtaining $\widehat\Omega^{(k)}$ for $1\le k\le K$, and use their entrywise values to construct candidate centroids.

For an entry $e=(i,j)$ with $i<j$, define the distance between auxiliary estimates $k$ and $l$ by $d_e(k,l)=|\widehat\Omega_e^{(k)}-\widehat\Omega_e^{(l)}|$. Consider the weighted complete graph $\mathcal G_e=(V_K,E_K)$, where $V_K=\{1,\ldots,K\}$, $E_K=\{(k,l):1\le k<l\le K\}$, and link $(k,l)$ has weight $d_e(k,l)$. We construct a minimum spanning tree (MST) $\mathcal T_e=(V_K,E_e^0)$ by selecting a cycle-free set $E_e^0\subseteq E_K$ that connects all vertices and minimizes $\sum_{(k,l)\in E_e^0}d_e(k,l)$ \citep{Grygorash2006,LiSang2019}. Since the estimates are scalar at a fixed entry, such a tree can be obtained by sorting their values and linking successive values.

\begin{figure}[!htbp]
\centering
\includegraphics[width=.94\textwidth]{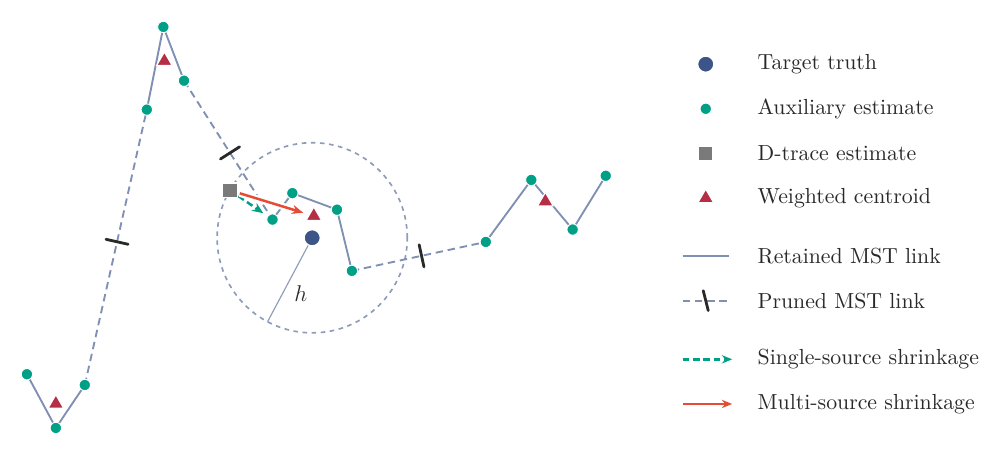}
\caption{Illustration of single-domain and multiple-domain shrinkage after MST pruning.}
\label{fig:mst-pruning}
\end{figure}

Next, prune $\mathcal T_e$ by removing links $(k,l)$ for which $d_e(k,l)>t_N$, where $t_N\ge0$ is a tuning parameter. This separates the tree into connected subtrees $\widehat{\mathcal T}_{e,m}=(\widehat C_{e,m},\widehat E_{e,m})$, $1\le m\le\widehat M_e$, where $\widehat C_{e,m}$ contains the auxiliary-domain indices and $\widehat E_{e,m}$ contains the retained links in subtree $m$. Each subtree defines a group of auxiliary estimates to be combined. For each component, form the sample-size-weighted centroid
\begin{equation}\label{eq:method-centers}
 \xi_e^m=
 \frac{\sum_{k\in\widehat C_{e,m}}n_k\widehat\Omega_e^{(k)}}
      {\sum_{k\in\widehat C_{e,m}}n_k},
 \qquad 1\le m\le\widehat M_e.
\end{equation}
These centroids serve as candidate auxiliary parameters for the target entry, with identical candidates used for $(i,j)$ and $(j,i)$. These operations are visually displayed in Figure~\ref{fig:mst-pruning}.

The weighted centroids combine information from multiple domains whose estimates are close. When these domains are informative for the target entry, this aggregation can provide a more stable auxiliary parameter than a single-domain estimate. Shrinking target entries toward these centroids can in turn yield a more accurate target precision matrix estimate than borrowing from a single auxiliary domain. Figure~\ref{fig:mst-pruning} illustrates how an informative centroid can be closer to the true target value than an individual auxiliary estimate.

With these auxiliary parameters, a fusion penalty is introduced, and the target precision matrix is estimated by locally minimizing
\begin{equation}\label{eq:method-objective}
 Q(\Omega)=L_D(\Omega)
       +\sum_{i\ne j}p_{\lambda_1}(|\Omega_{ij}|)
       +\sum_{i\ne j}\min_{1\le m\le\widehat M_{ij}}
                 p_{\lambda_2}(|\Omega_{ij}-\xi_{ij}^m|),
\end{equation}
where $p_{\lambda_j}$ abbreviates $p_{\lambda_j,a_j}$ with fixed $a_j>1$, $j=1,2$. For $K=1$, the sole candidate is $\xi_e^1=\widehat\Omega_e^{(1)}$, and \eqref{eq:method-objective} reduces to the single-domain criterion in Section~\ref{sec:method-single}. Under appropriate conditions, the theoretical results establish the existence of a strict local minimizer $\widehat\Omega$ that is positive definite, satisfies the stated estimation error bounds, and recovers the support of $\Omega^*$.

The D-trace loss fits the target data, while the two penalties control network sparsity and the use of auxiliary information. The first penalty shrinks small precision matrix entries to zero and thereby selects the edges of the target graph. The second penalty encourages an entry to approach a compatible auxiliary centroid. Because MCP is nondecreasing in distance, the minimum fusion penalty is attained by a centroid closest to the current entry value. Thus, an entry is encouraged toward one candidate rather than toward all auxiliary estimates simultaneously. The target loss balances this attraction against fit to the target data, and different entries can use different auxiliary components within the same precision matrix.
When $\mathcal A_e$ is nonempty, sufficiently accurate auxiliary estimates and suitable separation between components allow a candidate centroid to summarize the informative domains. If this centroid is close to $\Omega_e^*$, shrinking the target entry toward it can reduce estimation error relative to using the target data alone. The weighting in \eqref{eq:method-centers} also allows several informative domains to contribute to the same candidate, rather than restricting transfer to a single auxiliary estimate. This combines the benefit of borrowing across domains with the flexibility to use different sources of information for different entries. In contrast, when $\mathcal A_e$ is empty, or all candidate centroids are incompatible with the target entry, the transfer penalty should not force that entry toward an auxiliary value. The flat part of MCP provides the mechanism for this selective use of information.
The asymptotic unbiasedness of MCP helps limit interference between the two penalties. Near an informative centroid sufficiently separated from zero, the sparsity penalty becomes locally flat, allowing transfer shrinkage without additional shrinkage toward zero. Conversely, when all centroids are sufficiently distant from an entry, the transfer penalty becomes locally flat, leaving the target loss and sparsity penalty to guide estimation. This selective inactivity allows useful auxiliary information to contribute while preventing incompatible centroids from exerting a local shrinkage force, providing a mechanism for avoiding negative transfer.

\subsection{Computation}
\label{sec:method-computation}

The optimization problem is solved using the alternating direction method of multipliers (ADMM) \citep{Boyd2011}. Let $P(A,C)$ denote the sum of the sparsity penalty evaluated at $A$ and the transfer penalty evaluated at $C$ in \eqref{eq:method-objective}. Introducing two copies $A$ and $C$ of $\Omega$ gives the equivalent formulation
\begin{equation}\label{eq:method-splitting}
 \min_{\Omega,A,C}\; L_D(\Omega)+P(A,C),
 \qquad\text{subject to}\quad \Omega=A,\quad\Omega=C.
\end{equation}
All matrix variables are symmetric. With multipliers $\Lambda_1,\Lambda_2$ and an augmentation parameter $\rho>0$, the augmented Lagrangian is
\begin{equation*}
 \begin{split}
 \mathcal L_\rho={}&L_D(\Omega)+P(A,C)
 +\langle\Lambda_1,\Omega-A\rangle+\langle\Lambda_2,\Omega-C\rangle\\
 &+\frac{\rho}{2}\big\{\|\Omega-A\|_F^2+\|\Omega-C\|_F^2\big\},
 \end{split}
\end{equation*}
where $\langle H_1,H_2\rangle=\operatorname{tr}(H_1^\top H_2)$. Setting $B=\Lambda_1/\rho$ and $D=\Lambda_2/\rho$ yields the scaled form, up to terms constant in the primal variables,
\begin{equation}\label{eq:method-scaled}
 \widetilde{\mathcal L}_\rho=L_D(\Omega)+P(A,C)
 +\frac{\rho}{2}\big\{\|\Omega-A+B\|_F^2+\|\Omega-C+D\|_F^2\big\}.
\end{equation}

Writing its arguments in the order $(\Omega,A,B,C,D)$, the updates at iteration $t+1$ are
\begin{equation}\label{eq:method-iterations}
 \begin{aligned}
 \Omega^{(t+1)}&=\argmin_{\Omega}\,
 \widetilde{\mathcal L}_\rho(\Omega,A^{(t)},B^{(t)},C^{(t)},D^{(t)}),\\
 A^{(t+1)}&=\argmin_A\,
 \widetilde{\mathcal L}_\rho(\Omega^{(t+1)},A,B^{(t)},C^{(t)},D^{(t)}),\\
 C^{(t+1)}&\in\argmin_C\,
 \widetilde{\mathcal L}_\rho(\Omega^{(t+1)},A^{(t+1)},B^{(t)},C,D^{(t)}),\\
 B^{(t+1)}&=B^{(t)}+\Omega^{(t+1)}-A^{(t+1)},\quad
 D^{(t+1)}=D^{(t)}+\Omega^{(t+1)}-C^{(t+1)}.
 \end{aligned}
\end{equation}
The $A$ and $C$ updates are separable and together form one block. The quadratic $\Omega$ subproblem has a closed-form solution based on the eigendecomposition of $\hat\Sigma$ \citep{WangJiang2020}. For $\rho>\max(1/a_1,1/a_2)$, the $A$ and $C$ subproblems reduce to scalar quadratic terms plus MCP penalties and also admit closed-form solutions. The two dual updates are explicit. Thus, each iteration can be carried out in closed form.

In implementation, the auxiliary precision matrices can first be estimated separately and efficiently using the D-trace method. For each entry, the resulting scalar estimates are sorted and successive values linked to form an MST, after which pruning and weighted averaging require only a linear scan. With these auxiliary parameters, the availability of a closed-form solution for each ADMM step simplifies target estimation. In particular, the $\Omega$ update can be evaluated efficiently using the quadratic-loss solver of \citet{WangJiang2020}, with the eigendecomposition of $\hat\Sigma$ computed once and reused throughout the iterations.

\section{Theoretical Properties}
\label{sec:theory}

Let $S=\{(i,j):\Omega^*_{ij}\ne0\}$ denote the support of $\Omega^*$ and $S^c$ its complement. According to the informative auxiliary sets $\mathcal A_e$, define
\begin{equation}\label{eq:theory-blocks}
 \begin{aligned}
 S_A&=\{e=(i,j)\in S:i\ne j,\ \mathcal A_e\ne\varnothing\},
 &S_T&=S\setminus S_A,\\
 Z_A&=\{e\in S^c:\mathcal A_e\ne\varnothing\},
 &Z_T&=S^c\setminus Z_A.
 \end{aligned}
\end{equation}
The sets $S_A$ and $Z_A$ collect the nonzero and zero entries with informative auxiliary domains, respectively; $S_T$ and $Z_T$ contain the remaining entries in the support and its complement. Write $s_A=|S_A|$ and $s_T=|S_T|$. Let $d\ge1$ denote the maximum node degree of the target graph.

For a vector $x=(x_1,\ldots,x_q)^\top$, let $\|x\|_1=\sum_i|x_i|$ and $\|x\|_2=(\sum_i x_i^2)^{1/2}$. For a matrix $X=(X_{ij})$, write $\|X\|_\infty=\max_{i,j}|X_{ij}|$, $\|X\|_{1,\infty}=\max_i\sum_j|X_{ij}|$, $\|X\|_F=(\sum_{i,j}X_{ij}^2)^{1/2}$, and $\|X\|=\sup_{\|x\|_2=1}\|Xx\|_2$. The vector $\operatorname{vec}(X)$ stacks the columns of $X$, and $\operatorname{vec}(X)_T$ denotes its subvector indexed by $T$. For index sets $T_1$ and $T_2$, $X_{T_1T_2}$ denotes the submatrix with rows in $T_1$ and columns in $T_2$. For symmetric $X$, $\lambda_{\min}(X)$ and $\lambda_{\max}(X)$ are its smallest and largest eigenvalues. Let $\otimes$ denote the Kronecker product and set $\Gamma^*=\tfrac12(\Sigma^*\otimes I_p+I_p\otimes\Sigma^*)$, the population Hessian of the D-trace loss. The notation $\Gamma_{TT}^{*-1}$ refers to $(\Gamma^*_{TT})^{-1}$.

For the auxiliary estimates used in the theoretical analysis, suppose that each domain satisfies the regularity and sample-size conditions for D-trace estimation \citep{ZhangZou2014}. With suitably chosen tuning parameters, the D-trace estimate in each domain satisfies
\begin{equation}\label{eq:method-auxiliary-rate}
 \Pr\!\left\{\|\widehat\Omega^{(k)}-\Omega^{(k)}\|_\infty>
                C_D\sqrt{\frac{\log p}{n_k}}\right\}
 \le C_Np^{-c_N},\qquad 1\le k\le K,
\end{equation}
where $C_D,C_N,c_N$ are fixed positive constants.

For $\mathcal A_e\ne\varnothing$, let $N_{\mathcal A_e}=\sum_{k\in\mathcal A_e}n_k$. The analysis proceeds under the following regularity conditions.

\begin{Con}\label{con:irrepresentability}
For some fixed $\alpha\in(0,1]$, $\|\Gamma^*_{eS_T}\Gamma_{S_TS_T}^{*-1}\|_1\le1-\alpha$ for every $e\in Z_T$.
\end{Con}

\begin{Con}\label{con:signal}
For a sufficiently large constant $C_{\min}$, $|\Omega_e^*|>C_{\min}\sqrt{\log p/n}$ for every $e\in S$.
\end{Con}

\begin{Con}\label{con:separation}
If there are off-diagonal entries $e$ and domains $k\notin\mathcal A_e$, let $g$ be the smallest distance $|\Omega_e^{(k)}-\Omega_e^*|$ over such pairs and assume $g\gg h+\max_{1\le k\le K}\sqrt{\log p/n_k}+\lambda_2$.
\end{Con}

Condition~\ref{con:irrepresentability} is a blockwise counterpart of the irrepresentability condition for D-trace estimation. The usual D-trace condition involves $\Gamma^*_{eS}\Gamma_{SS}^{*-1}$ for $e\in S^c$ \citep{ZhangZou2014}, whereas the present condition concerns the blocks $S_T$ and $Z_T$ after accounting for informative auxiliary entries. When $\mathcal A_e=\varnothing$ for every off-diagonal entry, $S_T=S$ and $Z_T=S^c$, so it reduces to the usual D-trace condition. This condition controls the contribution of estimation error on $S_T$ to the loss gradient on $Z_T$.
Condition~\ref{con:signal} separates nonzero entries from estimation error, allowing recovery of the support and signs. Condition~\ref{con:separation} keeps noninformative auxiliary parameters sufficiently far from the target values, so their MCP branches are locally constant, simplifying the local form of the minimum MCP penalty.

The following theorems give the entrywise estimation error of the proposed estimator and establish support and sign recovery.

\begin{Mth}[Entrywise estimation error]\label{thm:estimation}
Under the model assumptions, the auxiliary estimation bound~\eqref{eq:method-auxiliary-rate}, and Conditions~\ref{con:irrepresentability}--\ref{con:separation}, suppose $\min_k n_k\ge n$ and $n>C_0d^2\log p$. Choose suitable tuning parameters with $\lambda_1=c_1\sqrt{\log p/n}$, $\lambda_2=c_2\sqrt{\log p/n}$ and $t_N\asymp h+\max_k\sqrt{\log p/n_k}$. For sufficiently large $n$, with probability at least $1-8p^{-2}-C_NKp^{-c_N}$, the objective~\eqref{eq:method-objective} admits a symmetric, positive-definite strict local minimizer $\widehat\Omega$ satisfying, uniformly over $e\in S$,
\begin{equation}\label{eq:theory-entry-rate}
 |\widehat\Omega_e-\Omega_e^*|
 \le C_E
 \begin{cases}
 \displaystyle\min\left\{h+\sqrt{\frac{|\mathcal A_e|\log p}{N_{\mathcal A_e}}},
                          \sqrt{\frac{\log p}{n}}\right\}, & e\in S_A,\\[1.2ex]
 \displaystyle\sqrt{\frac{\log p}{n}}, & e\in S_T.
 \end{cases}
\end{equation}
\end{Mth}

\begin{Mth}[Support and sign recovery]\label{thm:selection}
Under the conditions of Theorem~\ref{thm:estimation}, with probability at least $1-8p^{-2}-C_NKp^{-c_N}$, the local minimizer $\widehat\Omega$ satisfies
\[
 \operatorname{supp}(\widehat\Omega)=S,\qquad
 \operatorname{sign}(\widehat\Omega_e)=\operatorname{sign}(\Omega^*_e)\quad(e\in S).
\]
\end{Mth}

Support and sign recovery in Theorem~\ref{thm:selection} identify genuine edges while excluding absent ones and preserve the signs of conditional associations, providing structural guarantees analogous to those in classical sparse precision matrix estimation \citep{ZhangZou2014}.

The implications of Theorem~\ref{thm:estimation} can be understood by comparison with estimation based on target data alone. Under standard regularity conditions, the D-trace estimator based on target data alone has a maximum entrywise error of order $O_p(\sqrt{\log p/n})$ and a Frobenius error of order $O_p(\sqrt{(s_A+s_T)\log p/n})$ \citep{ZhangZou2014}. For an entry $e\in S_A$, if $h\ll\sqrt{\log p/n}$ and $\sqrt{|\mathcal A_e|\log p/N_{\mathcal A_e}}\ll\sqrt{\log p/n}$, the entrywise error is $O_p(h+\sqrt{|\mathcal A_e|\log p/N_{\mathcal A_e}})$, which is $o_p(\sqrt{\log p/n})$. The second requirement is equivalent to $N_{\mathcal A_e}/|\mathcal A_e|\gg n$, which holds, for example, when $\min_{k\in\mathcal A_e}n_k\gg n$. Thus, sufficiently large auxiliary samples can sharpen estimation of a target entry when the associated precision parameters are sufficiently close.

As a special case, suppose that $\mathcal A_e\ne\varnothing$ throughout the network and the preceding improvement conditions hold uniformly. Together with support recovery in Theorem~\ref{thm:selection}, the entrywise bounds imply $\max_{i\ne j}|\widehat\Omega_{ij}-\Omega^*_{ij}|=O_p(h+\max_{e:\mathcal A_e\ne\varnothing}\sqrt{|\mathcal A_e|\log p/N_{\mathcal A_e}})=o_p(\sqrt{\log p/n})$. This yields a uniform gain in estimation accuracy for the target graph.

The minimum in \eqref{eq:theory-entry-rate} further shows that incorporating auxiliary data with large parameter discrepancies does not increase the order of the estimation error relative to using target data alone. In particular, even when $h\gtrsim\sqrt{\log p/n}$, the entrywise error remains of order $O_p(\sqrt{\log p/n})$ under the stated conditions. This protection is tied to the MCP transfer penalty, whose derivative vanishes beyond $a_2\lambda_2$, so sufficiently distant auxiliary candidates exert no local shrinkage force. This mechanism limits the influence of incompatible auxiliary information and lets the target data guide estimation when transfer is unhelpful.

Related approaches address the risk of negative transfer by aggregating transfer and target-only estimates using held-out target observations \citep{LiCaiLi2023}, or by ranking sources through estimated differential-network sparsity and selecting their number by cross-validation, with a target-only fit included among the candidates \citep{ZhaoMaKolar2026}. For the proposed method, the transfer penalty provides this protection directly within the estimation criterion, without separately aggregating target-only and transfer estimates. Under these conditions, selective borrowing guards against negative transfer.

\begin{Cor}[Frobenius estimation error]\label{cor:frobenius}
Under the conditions of Theorem~\ref{thm:estimation}, with probability at least $1-8p^{-2}-C_NKp^{-c_N}$, the local minimizer $\widehat\Omega$ satisfies the bound
\begin{equation}\label{eq:theory-matrix-rates}
 \|\widehat\Omega-\Omega^*\|_F
 \le C_E\left\{\sqrt{s_A}\min\left(
 h+\max_{e:\mathcal A_e\ne\varnothing}
 \sqrt{\frac{|\mathcal A_e|\log p}{N_{\mathcal A_e}}},
 \sqrt{\frac{\log p}{n}}\right)
 +\sqrt{\frac{s_T\log p}{n}}\right\}.
\end{equation}
\end{Cor}

Combining the entrywise bounds in Theorem~\ref{thm:estimation} with support recovery in Theorem~\ref{thm:selection} yields the Frobenius error bound in Corollary~\ref{cor:frobenius}. If the entrywise improvement conditions hold uniformly over informative entries, the $S_A$ contribution to the Frobenius bound improves from order $\sqrt{s_A\log p/n}$ to $\sqrt{s_A}\{h+\max_{e:\mathcal A_e\ne\varnothing}\sqrt{|\mathcal A_e|\log p/N_{\mathcal A_e}}\}$. The resulting gain in the full bound depends on the extent of informative support and the remaining contribution $\sqrt{s_T\log p/n}$.

In the extreme case where all informative auxiliary sets are empty and the auxiliary parameters satisfy the separation condition, $S_A=\varnothing$ and $S_T=S$. The bounds then reduce to $\|\widehat\Omega-\Omega^*\|_\infty=O_p(\sqrt{\log p/n})$ and $\|\widehat\Omega-\Omega^*\|_F=O_p(\sqrt{|S|\log p/n})$, matching the target-only orders.

If informative auxiliary domains are available at only some entries, the estimation errors at those entries can still be of smaller order, while those at the remaining entries retain the order achieved using target-domain data alone. These improvements in estimation error orders therefore depend on element-wise local similarity rather than overall similarity between the target and auxiliary domains. Useful information can be borrowed at compatible entries even when the domains differ substantially elsewhere.
\section{Simulation}
\label{sec:simulation}
\subsection{Simulation Settings}
\label{sec:simulation-settings}

In this section, local similarity is constructed using block-diagonal precision matrices. Let the target matrix be \(\Omega^*=\operatorname{blockdiag}(B_1,\ldots,B_m)\), and construct auxiliary matrices \(\Omega^{(k)}=\operatorname{blockdiag}(B_1^{(k)},\ldots,B_m^{(k)})\) using the same block partition. For a selected block \(\ell\), set \(B_\ell^{(k)}=B_\ell+R_\ell^{(k)}\), where \(R_\ell^{(k)}\) is a symmetric perturbation with zero diagonal and \(\|R_\ell^{(k)}\|_\infty\le h\). We use \(h=0.1\sqrt{\log(p)/n}\). Consequently, the retained block is locally similar to its target counterpart, and domain \(k\) belongs to \(\mathcal A_e\) for off-diagonal entries \(e\) in that block. The remaining blocks need not resemble the target blocks: they may be diagonal or have substantially different entries. Thus, auxiliary matrices can provide information at selected positions despite large differences elsewhere. The corresponding covariance matrices are obtained by inverting the constructed precision matrices, and observations in each domain are then independently generated from the corresponding zero-mean multivariate Gaussian distribution. Two experiments are designed to examine how auxiliary information improves estimation of the target precision matrix.

\begin{figure}[!htbp]
\centering
\includegraphics[width=.76\textwidth]{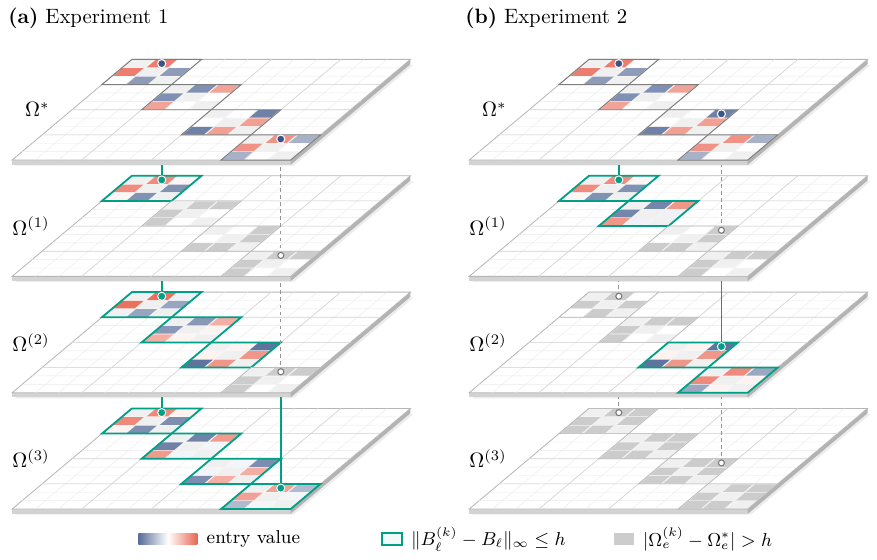}
\caption{Simplified illustration of local similarity in the two experiments.}
\label{fig:simulation-designs}
\end{figure}

\paragraph*{Experiment 1: Varying the Number of Auxiliary Domains} Set \(p=400\), \(n=300\), and \(n_k=600\) for each auxiliary domain. The target precision matrix consists of 20 blocks of size 20. We first randomly order the blocks, and then construct five auxiliary matrices that retain perturbed versions of the first 1, 6, 10, 15, and 20 target blocks, respectively, while using identity matrices for the remaining blocks. Figure~\ref{fig:simulation-designs}(a) illustrates how the perturbed blocks are nested across auxiliary domains. We use the first \(K\) auxiliary domains and vary \(K\in\{1,2,3,4,5\}\). As \(K\) increases, the informative auxiliary set \(\mathcal A_e\) becomes nonempty for more target entries, until every entry has informative auxiliary data at \(K=5\). This design examines whether estimation improves as the number of target entries with nonempty informative auxiliary sets increases.

\paragraph*{Experiment 2: Varying the Auxiliary Sample Size} Set \(p=300\), \(n=200\), and \(K=10\), and vary the common auxiliary sample size as \(n_k\in\{400,600,800,1000,1200\}\). The target precision matrix has ten blocks of not necessarily equal sizes. Their indices are randomly partitioned into five pairs, and each of the first five auxiliary domains retains a different pair of perturbed target blocks, using diagonal matrices for the remaining blocks. The other five auxiliary domains contain dense blocks with substantially different entries, allowing us to assess whether incompatible auxiliary information leads to negative transfer. Figure~\ref{fig:simulation-designs}(b) illustrates the complementary block pairs and an incompatible domain. The number of domains and the block-retention scheme remain unchanged as \(n_k\) varies, so the availability of informative auxiliary data at each target entry is fixed. This design examines whether increasing the auxiliary sample size improves estimation by exploiting local similarity despite substantial overall differences between domains.

Both experiments consider three graph structures commonly used in Gaussian graphical model simulations. For the \emph{tridiagonal graph}, the precision matrix has nonzero entries only on the main diagonal and the two adjacent diagonals. The \emph{power-law graph} is generated through preferential attachment, with a few nodes having high degrees and most nodes having low degrees. In the \emph{nearest-neighbor graph}, each node connects only to a few of its nearest neighbors; the number of nearest neighbors is set to three in our experiments. These structures assess performance across networks with different connectivity patterns.

The proposed method is compared with the target-only D-trace estimator \citep{ZhangZou2014} and CLIME \citep{CaiLiuLuo2011}, as well as multi-task graphical lasso (MT-Glasso; \citealp{GuoEtAl2011}) and Trans-CLIME \citep{LiCaiLi2023}. MT-Glasso jointly estimates multiple networks. Auxiliary precision matrices for the proposed method are estimated separately using D-trace. In Experiment~2, the proposed method and MT-Glasso receive all ten auxiliary domains, while Trans-CLIME receives the first five domains with retained target blocks.

Estimation accuracy is measured by the Frobenius error \(\|\widehat\Omega-\Omega^*\|_F\), the maximum entrywise error \(\|\widehat\Omega-\Omega^*\|_\infty\), and the spectral error \(\|\widehat\Omega-\Omega^*\|\), computed on the full matrix without normalization. Graph recovery is evaluated by the true positive rate (TPR) and false positive rate (FPR), i.e., the proportions of true edges recovered and true nonedges incorrectly selected, respectively. Smaller errors and FPR, together with larger TPR, indicate better performance. Each experiment is replicated 100 times, and the results are summarized by means and standard deviations.

\subsection{Simulation Results}
\label{sec:simulation-results}

\begin{figure}[!htbp]
\centering
\includegraphics[width=\textwidth]{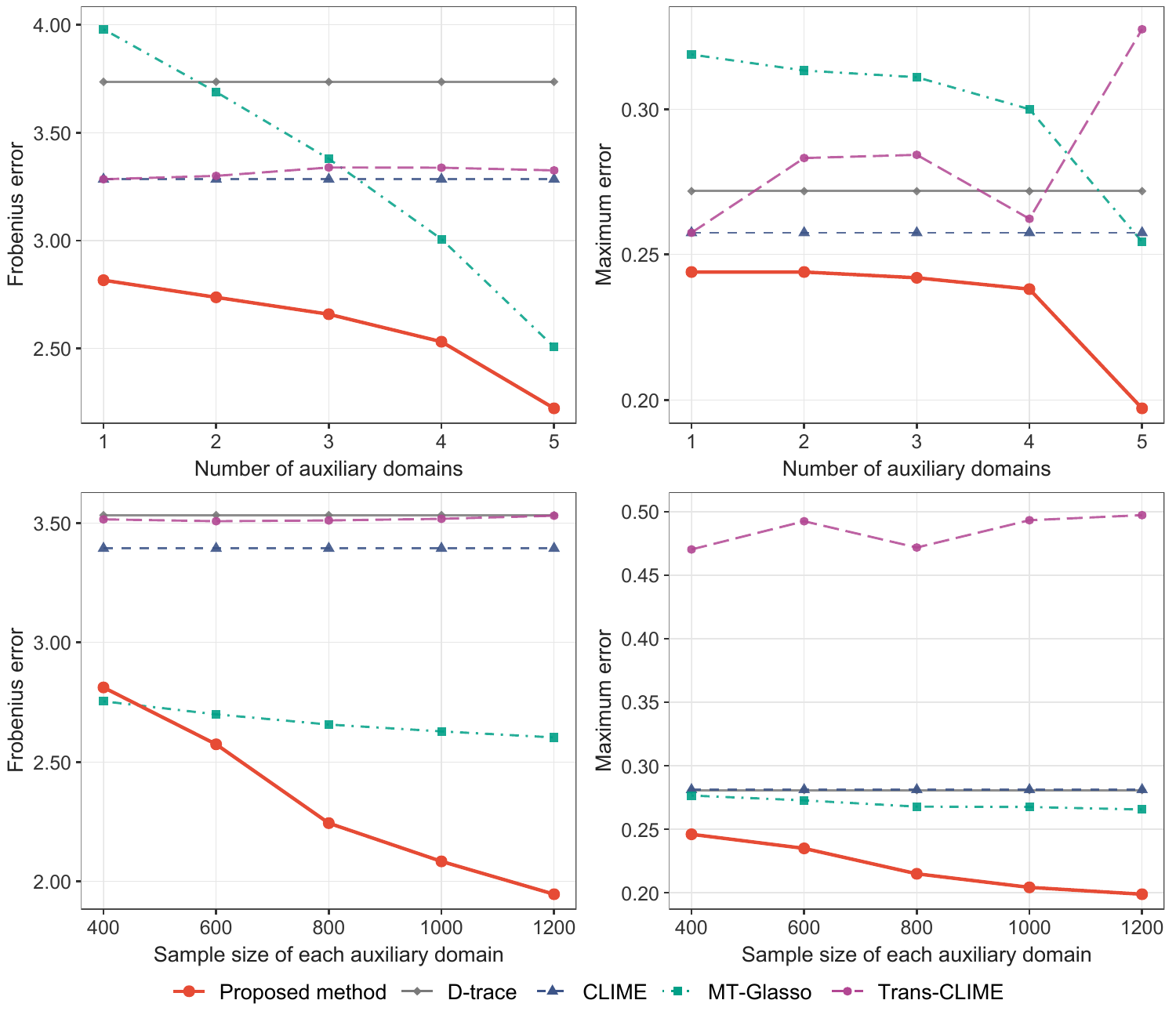}
\caption{Nearest-neighbor graph. Rows correspond to Experiments 1 (top) and 2 (bottom); columns show Frobenius error (left) and maximum entrywise error (right).}
\label{fig:sim-nearest-neighbor}
\end{figure}

Figure~\ref{fig:sim-nearest-neighbor} shows the Frobenius and maximum entrywise errors for both nearest-neighbor experiments. Tables~\ref{tab:sim-ex1-nearest-neighbor} and~\ref{tab:sim-ex2-nearest-neighbor} report the numerical results.

The Frobenius and maximum entrywise errors of the proposed method decrease as the number of auxiliary domains or the auxiliary sample size increases. In Experiment~1, increasing \(K\) from 1 to 5 reduces the Frobenius error from 2.8160 to 2.2221 and the maximum entrywise error from 0.2440 to 0.1971. Estimation improves as locally similar auxiliary information becomes available for more target entries. In Experiment~2, increasing \(n_k\) from 400 to 1200 reduces the corresponding errors from 2.8119 to 1.9469 and from 0.2460 to 0.1988. With local information coverage held fixed, larger auxiliary samples improve estimation despite substantial overall differences between domains. These trends are qualitatively consistent with Theorem~\ref{thm:estimation} and Corollary~\ref{cor:frobenius}, which relate estimation gains to the extent of informative support and the accuracy of the corresponding auxiliary information under the stated conditions.

\begin{table}[!htbp]
\centering
\footnotesize
\renewcommand{\arraystretch}{1.10}
\caption{Experiment 1, nearest-neighbor graph.}
\label{tab:sim-ex1-nearest-neighbor}
\begin{tabular*}{\linewidth}{@{\extracolsep{\fill}}l@{}c@{}c@{}c@{}c@{}c@{}c@{}}
\toprule
Method & \(K\) & Frobenius & Maximum & Spectral & TPR & FPR \\
\midrule
D-trace & -- & 3.7353 (0.0983) & 0.2718 (0.0099) & 0.6608 (0.0600) & 0.9037 (0.0094) & 0.0009 (0.0001) \\[3pt]
CLIME & -- & 3.2840 (0.0857) & 0.2575 (0.0144) & 0.6091 (0.0553) & 0.9487 (0.0037) & 0.0121 (0.0006) \\[3pt]
MT-Glasso & 1 & 3.9792 (0.1681) & 0.3188 (0.0208) & 0.7960 (0.0544) & 0.7733 (0.0340) & 0.0001 (0.0001) \\
 & 2 & 3.6884 (0.1829) & 0.3133 (0.0181) & 0.7839 (0.0639) & 0.8147 (0.0372) & 0.0001 (0.0000) \\
 & 3 & 3.3790 (0.1640) & 0.3110 (0.0163) & 0.7531 (0.0598) & 0.8560 (0.0350) & 0.0001 (0.0000) \\
 & 4 & 3.0065 (0.1501) & 0.3000 (0.0224) & 0.7077 (0.0896) & 0.9088 (0.0283) & 0.0001 (0.0001) \\
 & 5 & 2.5066 (0.1058) & 0.2544 (0.0272) & 0.5452 (0.0825) & 0.9619 (0.0132) & 0.0002 (0.0001) \\[3pt]
Trans-CLIME & 1 & 3.2840 (0.0857) & 0.2575 (0.0144) & 0.6091 (0.0553) & 0.9487 (0.0037) & 0.0121 (0.0006) \\
 & 2 & 3.2996 (0.0871) & 0.2832 (0.0445) & 0.6093 (0.0554) & 0.9487 (0.0037) & 0.0125 (0.0008) \\
 & 3 & 3.3384 (0.0867) & 0.2843 (0.0646) & 0.6114 (0.0545) & 0.9500 (0.0054) & 0.0194 (0.0038) \\
 & 4 & 3.3375 (0.0771) & 0.2623 (0.0164) & 0.6007 (0.0625) & 0.9528 (0.0051) & 0.0355 (0.0055) \\
 & 5 & 3.3250 (0.0635) & 0.3275 (0.0639) & 0.5900 (0.0573) & 0.9550 (0.0052) & 0.0612 (0.0099) \\[3pt]
Proposed method & 1 & 2.8160 (0.1005) & 0.2440 (0.0264) & 0.5780 (0.0576) & 0.9563 (0.0086) & 0.0088 (0.0003) \\
 & 2 & 2.7367 (0.1129) & 0.2440 (0.0263) & 0.5668 (0.0714) & 0.9646 (0.0055) & 0.0088 (0.0002) \\
 & 3 & 2.6583 (0.0902) & 0.2420 (0.0264) & 0.5485 (0.0798) & 0.9705 (0.0052) & 0.0088 (0.0002) \\
 & 4 & 2.5309 (0.0479) & 0.2381 (0.0254) & 0.5300 (0.0858) & 0.9768 (0.0069) & 0.0067 (0.0018) \\
 & 5 & 2.2221 (0.0811) & 0.1971 (0.0427) & 0.4348 (0.0671) & 0.9932 (0.0037) & 0.0031 (0.0006) \\
\bottomrule
\end{tabular*}
\end{table}

Compared with the target-only D-trace and CLIME estimators, the proposed method achieves smaller Frobenius and maximum entrywise errors in both nearest-neighbor experiments, demonstrating the benefit of auxiliary information beyond the fixed target sample. For example, at \(K=5\) in Experiment~1, its Frobenius error is 2.2221, compared with 3.7353 for D-trace and 3.2840 for CLIME. It also generally improves on Trans-CLIME and MT-Glasso in terms of these errors. At \(n_k=1200\) in Experiment~2, the Frobenius errors are 1.9469, 3.5302, and 2.6027 for the proposed method, Trans-CLIME, and MT-Glasso, respectively. MT-Glasso has a slightly smaller Frobenius error at the smallest auxiliary sample size, but the proposed method improves more as \(n_k\) increases. In particular, the gains over Trans-CLIME highlight the value of borrowing information at locally similar entries when domains differ substantially elsewhere. Together with the improvements over target-only estimation, these findings provide empirical support for the proposed method's protection against negative transfer in the settings considered.

\begin{table}[!htbp]
\centering
\footnotesize
\renewcommand{\arraystretch}{1.10}
\caption{Experiment 2, nearest-neighbor graph.}
\label{tab:sim-ex2-nearest-neighbor}
\begin{tabular*}{\linewidth}{@{\extracolsep{\fill}}l@{}c@{}c@{}c@{}c@{}c@{}c@{}}
\toprule
Method & \(n_k\) & Frobenius & Maximum & Spectral & TPR & FPR \\
\midrule
D-trace & -- & 3.5325 (0.2128) & 0.2808 (0.0166) & 0.6739 (0.0595) & 0.8775 (0.0330) & 0.0033 (0.0023) \\[3pt]
CLIME & -- & 3.3935 (0.1273) & 0.2811 (0.0161) & 0.6579 (0.0559) & 0.9062 (0.0150) & 0.0097 (0.0008) \\[3pt]
MT-Glasso & 400 & 2.7539 (0.1530) & 0.2765 (0.0180) & 0.6410 (0.0824) & 0.8858 (0.0232) & 0.0003 (0.0001) \\
 & 600 & 2.6993 (0.1554) & 0.2727 (0.0179) & 0.6317 (0.0806) & 0.9004 (0.0215) & 0.0003 (0.0001) \\
 & 800 & 2.6567 (0.1449) & 0.2678 (0.0207) & 0.6165 (0.0851) & 0.9140 (0.0187) & 0.0003 (0.0001) \\
 & 1000 & 2.6281 (0.1371) & 0.2675 (0.0203) & 0.6065 (0.0909) & 0.9204 (0.0155) & 0.0003 (0.0001) \\
 & 1200 & 2.6027 (0.1368) & 0.2655 (0.0218) & 0.5996 (0.0913) & 0.9266 (0.0143) & 0.0003 (0.0001) \\[3pt]
Trans-CLIME & 400 & 3.5149 (0.1643) & 0.4703 (0.1055) & 0.6686 (0.0653) & 0.9092 (0.0147) & 0.0184 (0.0056) \\
 & 600 & 3.5072 (0.1242) & 0.4925 (0.0768) & 0.6600 (0.0539) & 0.9098 (0.0150) & 0.0217 (0.0043) \\
 & 800 & 3.5104 (0.1367) & 0.4718 (0.0888) & 0.6507 (0.0421) & 0.9109 (0.0126) & 0.0217 (0.0041) \\
 & 1000 & 3.5172 (0.1410) & 0.4933 (0.0770) & 0.6585 (0.0514) & 0.9114 (0.0150) & 0.0232 (0.0045) \\
 & 1200 & 3.5302 (0.1380) & 0.4973 (0.0627) & 0.6488 (0.0522) & 0.9123 (0.0124) & 0.0255 (0.0058) \\[3pt]
Proposed method & 400 & 2.8119 (0.0904) & 0.2460 (0.0157) & 0.5835 (0.0687) & 0.9574 (0.0121) & 0.0058 (0.0012) \\
 & 600 & 2.5740 (0.0997) & 0.2349 (0.0222) & 0.5423 (0.0566) & 0.9787 (0.0094) & 0.0033 (0.0008) \\
 & 800 & 2.2442 (0.0734) & 0.2149 (0.0209) & 0.4643 (0.0582) & 0.9888 (0.0051) & 0.0036 (0.0008) \\
 & 1000 & 2.0843 (0.0795) & 0.2042 (0.0204) & 0.4425 (0.0546) & 0.9919 (0.0043) & 0.0029 (0.0010) \\
 & 1200 & 1.9469 (0.0691) & 0.1988 (0.0212) & 0.3971 (0.0554) & 0.9935 (0.0061) & 0.0023 (0.0009) \\
\bottomrule
\end{tabular*}
\end{table}

The remaining metrics provide complementary evidence. The proposed method also performs favorably in spectral error and TPR. In Experiment~1, its spectral error decreases from 0.5780 to 0.4348 and its TPR increases from 0.9563 to 0.9932 as \(K\) increases. In Experiment~2, the corresponding changes are from 0.5835 to 0.3971 and from 0.9574 to 0.9935 as \(n_k\) increases. Its FPR is not always the smallest, but remains low, reaching 0.0031 at \(K=5\) and 0.0023 at \(n_k=1200\) in the two experiments. Thus, the gains in edge recovery are accompanied by a small proportion of false selections among true nonedges.

The results for the tridiagonal and power-law graphs show similar overall patterns. Frobenius and maximum entrywise errors generally decrease as the number of auxiliary domains or the auxiliary sample size increases, and the proposed method generally compares favorably with the competing estimators. Spectral errors and TPR also improve as more auxiliary information becomes available, while FPR remains low in the reported settings. Taken together, these simulations are consistent with the theoretical conclusion that informative auxiliary information at more target entries and more accurate auxiliary estimates can improve precision matrix estimation.

\section{Real Data Analysis}
\label{sec:real-data}

The functional diversity of tumor-infiltrating T cells is central to understanding colorectal cancer (CRC) immunity. Single-cell profiling has identified distinct T-cell states and developmental relationships among them, providing a basis for studying how antitumor responses coexist with immune suppression \citep{ZhangEtAl2018CRC}. Beyond differences in marginal expression, a network analysis can characterize conditional associations among signaling genes within a particular cellular state.  Related tumor-derived T-cell CD4 subgroups share a tissue environment and parts of their signaling machinery, yet differences in differentiation and activation may alter individual associations. This setting provides a biologically motivated example of local transfer: an auxiliary subgroup may inform selected elements of the target precision matrix without requiring the two subgroups to share an entire network.

The analysis uses \href{https://www.ncbi.nlm.nih.gov/geo/query/acc.cgi?acc=GSE108989}{GSE108989}, a publicly available Smart-seq2 dataset of T cells collected from peripheral blood, adjacent normal tissue, and tumors of 12 treatment-naive CRC patients \citep{ZhangEtAl2018CRC,ZhangEtAl2019CRC}. The original study provided the T-cell annotations used here; we retained these annotations and treated each tumor-derived CD4 subgroup as a separate domain without reclustering or subsampling. Among the seven tumor-derived CD4 subgroups containing at least 40 cells, CD4-C06-CXCR5 was designated as the target domain because this CXCR5-marked subgroup is of interest for its potential involvement in follicular helper T (Tfh)-cell activity and has been discussed in connection with tertiary lymphoid structures and antitumor immunity in mouse models of CRC \citep{OveracreDelgoffeEtAl2021}. Moreover, it was the smallest eligible subgroup, with 48 cells, and therefore represents a challenging low-sample setting for network estimation. We restrict auxiliary domains to the same tissue and lineage to provide a common biological context while retaining heterogeneity across cellular states.

We focused on genes in the T-cell receptor (TCR) signaling pathway, \href{https://www.kegg.jp/kegg-bin/show_pathway?map=hsa04660&show_description=show}{KEGG hsa04660} \citep{KanehisaEtAl2023}. This pathway connects antigen recognition and costimulation to downstream processes involved in T-cell activation and differentiation, making it relevant both to the target state and to its related CD4 populations. A pathway-based analysis also limits the dimension when the target subgroup is small. Following normalization and log transformation, genes with missing values or expression standard deviations below 0.25 are excluded, and the retained expression data are centered and standardized. The resulting analysis contains $p=77$ genes, $n=48$ target cells, and $\sum_{k=1}^{K}n_k=2{,}341$ auxiliary cells from $K=6$ domains.

\begin{figure}[!htbp]
\centering
\includegraphics[width=\textwidth]{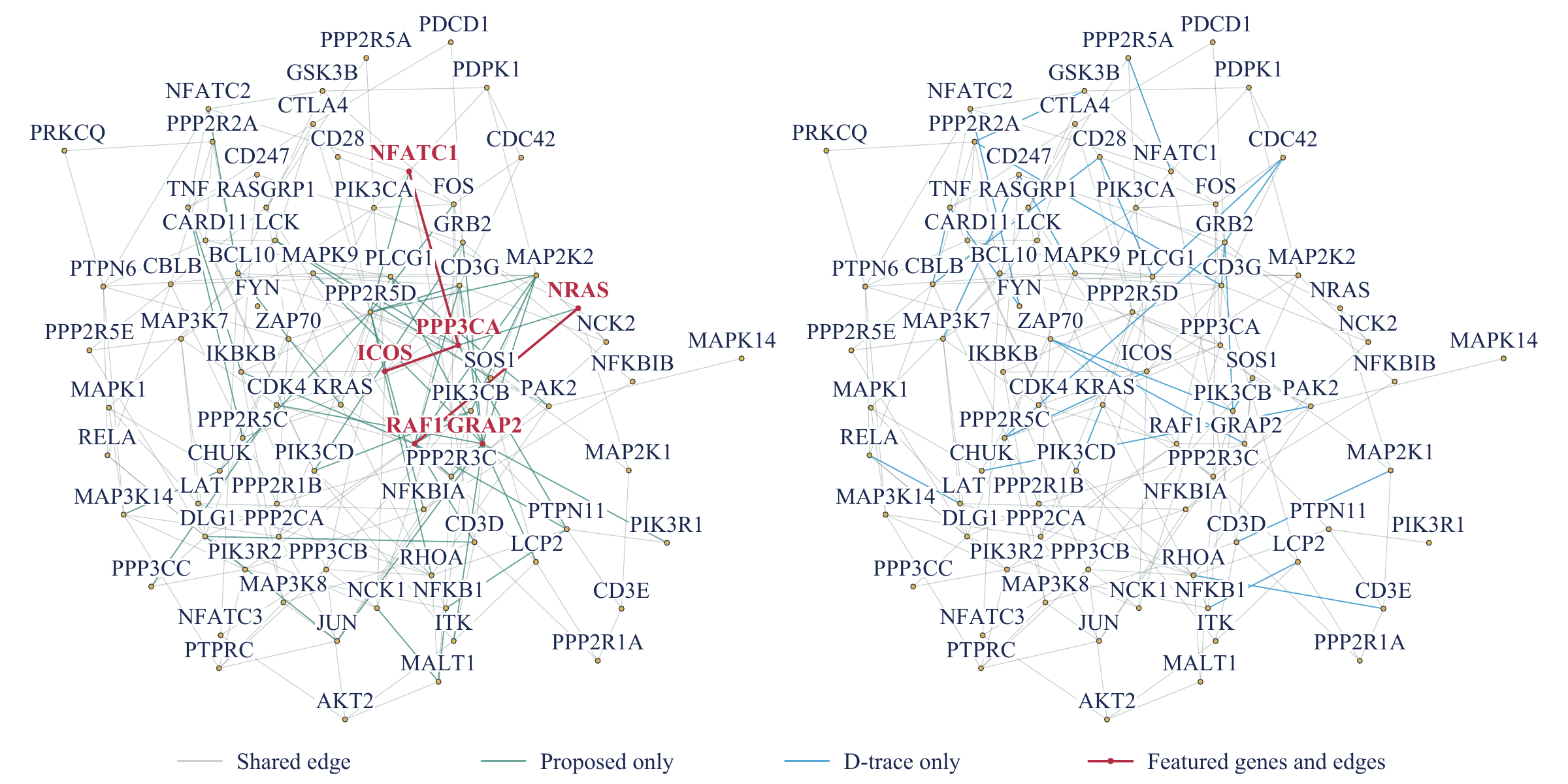}
\caption{Estimated TCR signaling networks for CD4-C06-CXCR5: the proposed method (left) and target-only D-trace (right).}
\label{fig:real-data-networks}
\end{figure}

\subsection{Network Analysis Results}
\label{sec:real-data-results}

Figure~\ref{fig:real-data-networks} compares the target networks estimated by the proposed method using the six auxiliary domains and by D-trace using only target cells. Shared edges are gray, method-specific edges are teal or light blue, and selected genes and edges discussed below are highlighted in red in the left panel. Both methods use the same 77 genes and processed expression data; the proposed method constructs auxiliary parameters from separately fitted auxiliary networks. The estimated networks have 222 and 201 edges, respectively, including 175 shared edges.

Compared with target-only D-trace estimation, the proposed method identifies additional edges involving NRAS--RAF1, PPP3CA--NFATC1, and ICOS--PPP3CA. The NRAS--RAF1 association may reflect coordination within RAS effector signaling, consistent with interaction mapping that identified binding between activated NRAS and RAF1 \citep{KellyEtAl2020}. PPP3CA encodes a catalytic subunit of calcineurin, and its association with NFATC1 may indicate coordinated calcineurin--NFAT activity; structural experiments have demonstrated binding of an NFATc1-derived motif to calcineurin's catalytic domain \citep{GalEtAl2014}. The ICOS--PPP3CA edge may further connect costimulation to this signaling branch, in line with evidence that ICOS induces an NFAT program supporting follicular T-cell function \citep{SethEtAl2023}. These additional associations suggest that borrowing information from related CD4 subgroups can identify biologically plausible connections among receptor signaling, costimulation, and downstream responses in a small target population.

The comparison also highlights differences in hub structure. GRAP2 and RAF1 emerge as prominent hubs under the proposed method but have fewer connections in the D-trace network, while PPP3CA also becomes more connected. GRAP2 encodes the adaptor GADS, whose involvement in calcium mobilization and TCR-induced cytokine release has been demonstrated in a human CD4 T-cell line \citep{BilalEtAl2015}; its prominence may reflect coordination of proximal TCR signaling. The RAF1 hub may indicate a role in linking RAS activity to downstream responses, consistent with structural evidence on RAS-mediated RAF1 activation \citep{TranEtAl2021}. PPP3CA may point to the involvement of calcineurin-dependent helper-cell activity, supported by evidence that calcineurin inhibition suppresses human Tfh cells and their capacity to support B-cell responses \citep{WallinEtAl2018}. By highlighting these signaling components, the proposed method may help characterize how receptor activation and helper-cell functions are organized within the CXCR5-marked target subgroup.

Together, the additional edges and more prominent hubs illustrate how incorporating auxiliary subgroups can change the estimated target network. Their links to known T-cell signaling and helper-cell functions support the biological plausibility of these associations and provide hypotheses for further investigation in a sparsely sampled cellular state.

\filbreak
\section{Discussion}
\label{sec:discussion}

This paper develops a local transfer learning framework for high-dimensional Gaussian graphical models. The theoretical analysis establishes estimation error bounds and support recovery for a strict local minimizer under suitable conditions. These results show that local transfer can improve estimation with informative auxiliary data and avoid negative transfer by retaining the target-only error order when such information is unhelpful. Simulations demonstrate the benefits of this approach under local similarity, and the analysis of colorectal cancer T-cell data illustrates its utility for exploring gene associations.

\pdfbookmark[1]{References}{references}

\end{document}